# A site-resolved representation for language-model reasoning on large crystals

Jaehwan Choi[1], Kunik Jang[1], and Yousung Jung[1,2*]

[1] Department of Chemical and Biological Engineering (BK21 four), and Institute of Chemical Processes, Seoul National University, 1 Gwanak-ro, Gwanak-gu, Seoul 08826, Korea

[2] Institute of Engineering Research, Seoul National University, 1 Gwanak-ro, Gwanak-gu, Seoul 08826, Korea

* Email: yousung.jung@snu.ac.kr

## ABSTRACT

Language-model agents can design materials, yet they struggle to interpret atomic arrangements in large crystals. Here we introduce Crystal Society, a site-resolved dual representation built on a periodic crystal graph. Each atom’s simulation index links deterministic geometric measurements to a chemical observation written by a lightweight language model. Bonded atoms exchange these observations. A downstream language model achieved 99.1% atom-set F1 across 96 queries at the 3,200-atom target. LLM annotations raised local-environment macro F1 from 79.0% to 83.7%. The model identified element-specific changes in coordination shells more accurately with the target atom’s observation (65.1%) than with another’s (44.6%). Shuffling the sources of neighborhood labels reduced boundary macro F1 from 72.2% to 42.3%. Atom indices guided trajectory analysis and first-principles force calculations. With deterministic and LLM-assisted site selection, fine-tuning reduced force errors on held-out defects in eight and seven of ten materials, respectively.

Language model-based agent systems can now design candidate materials and help evaluate their properties.[1–8] They have generated inorganic crystal structures for computational stability screening, and structure-aware models can estimate properties such as formation energy from a candidate structure.[9] To assess the geometry of a generated crystal or decide how to revise it, an agent needs to read three-dimensional relationships from atomic coordinates, including which atoms are neighbors across a periodic boundary. These relationships become harder for a language model to recover from a coordinate list as the cell grows.[10] In atomistic simulations, repeating the unit cell to form a supercell lengthens the coordinate list while preserving the local geometry around every atom.[11]

The crystallographic information file (CIF) is a standard text format for recording a crystal’s unit cell, atomic species and fractional coordinates.[12] In a large supercell, two atoms joined by a bond can appear hundreds of rows apart in the coordinate table. Other representations make some of these relationships explicit. Robocrystallographer[13] describes the coordination of individual sites and how their coordination polyhedra connect, while SLICES[14] encodes periodic connectivity in a string from which a crystal structure can be reconstructed. In the MatText[15] benchmarks, language models made limited use of atomic coordinates when predicting crystal properties. A crystal graph offers a natural starting point for spatial reasoning because it connects each atom directly to its periodic neighbors.[16] Graph neural networks update atomic features by passing numerical messages along these edges. This local exchange also underlies interatomic potentials used to simulate systems containing thousands of atoms.[17,18] Can a language model describe the chemistry of an individual atom and use observations from its neighbors to place that atom within a larger region of the crystal?

Here we introduce Crystal Society, a site-resolved dual representation that links each atom’s geometry to a written interpretation of its local chemistry. A periodic crystal graph records each atom’s simulation index, coordinates and connectivity. At each node, a lightweight language model can interpret local geometric measurements and revise its observation after exchanging reports with bonded neighbors. The graph separately summarizes the initial judgments of surrounding atoms by graph distance. A downstream language model can thus distinguish two atoms with similar local environments when one lies within an undisturbed region and the other borders a rearranged region.

Using Crystal Society, we show that a language model can locate sites by their bonding relationships in large supercells and reuse the same records to answer new structural questions. In heated crystals, the model identifies atoms whose local environments rearrange while their coordination numbers remain unchanged. We examine which chemical changes an atom’s own observation captures and how the initial judgments of nearby atoms help distinguish a boundary site from an interior site. The original atom indices also connect these interpretations to calculations. We use them to compare motion in the core and at the boundary of a rearranged region in molecular dynamics trajectories and to specify sites for electronic-state initialization. To refine a machine-learned interatomic potential, we select local environments for first-principles force calculations. Fine-tuning on the resulting forces reduces prediction errors on held-out defect structures in most of the materials tested. These applications suggest that atom-indexed records could provide a common foundation for materials agents to interpret a crystal and choose what to calculate next.

# Results

## Design principles of Crystal Society

Crystal Society pairs two descriptions of each atom’s local environment under a single simulation index. In a conventional crystal graph, each atom carries a numerical feature vector, and bonds define the paths along which neighboring atoms exchange messages (**Figure 1a**). Crystal Society preserves this topology and replaces each node’s feature vector with an indexed record of its geometry and chemical environment. In rock-salt NaCl, for example, a deterministic component identifies six $Cl^-$ neighbors around a $Na^+$ ion and computes Cl–Na–Cl angles of 90° and 180°. A lightweight language model (GPT-6-Luna) at the same node can interpret these measurements and describe the coordination shell as octahedral (**Figure 1b**).

Bonded nodes exchange their observations. Each node can revise its own assessment after reading reports from its neighbors, while the graph separately counts their initial environment labels by bond distance (**Figure 1c**). A downstream language model can then examine both an atom’s local chemistry and the distribution of environments around it. In CrSBr, for example, a Cr atom retains six neighbors as its coordination shell changes from four S and two Br atoms to two S and four Br atoms. Using the same representation, the model can query sites across large crystals, identify the boundaries of rearranged regions and pass selected atom indices directly to molecular dynamics or electronic-structure calculations (**Figure 1d**).

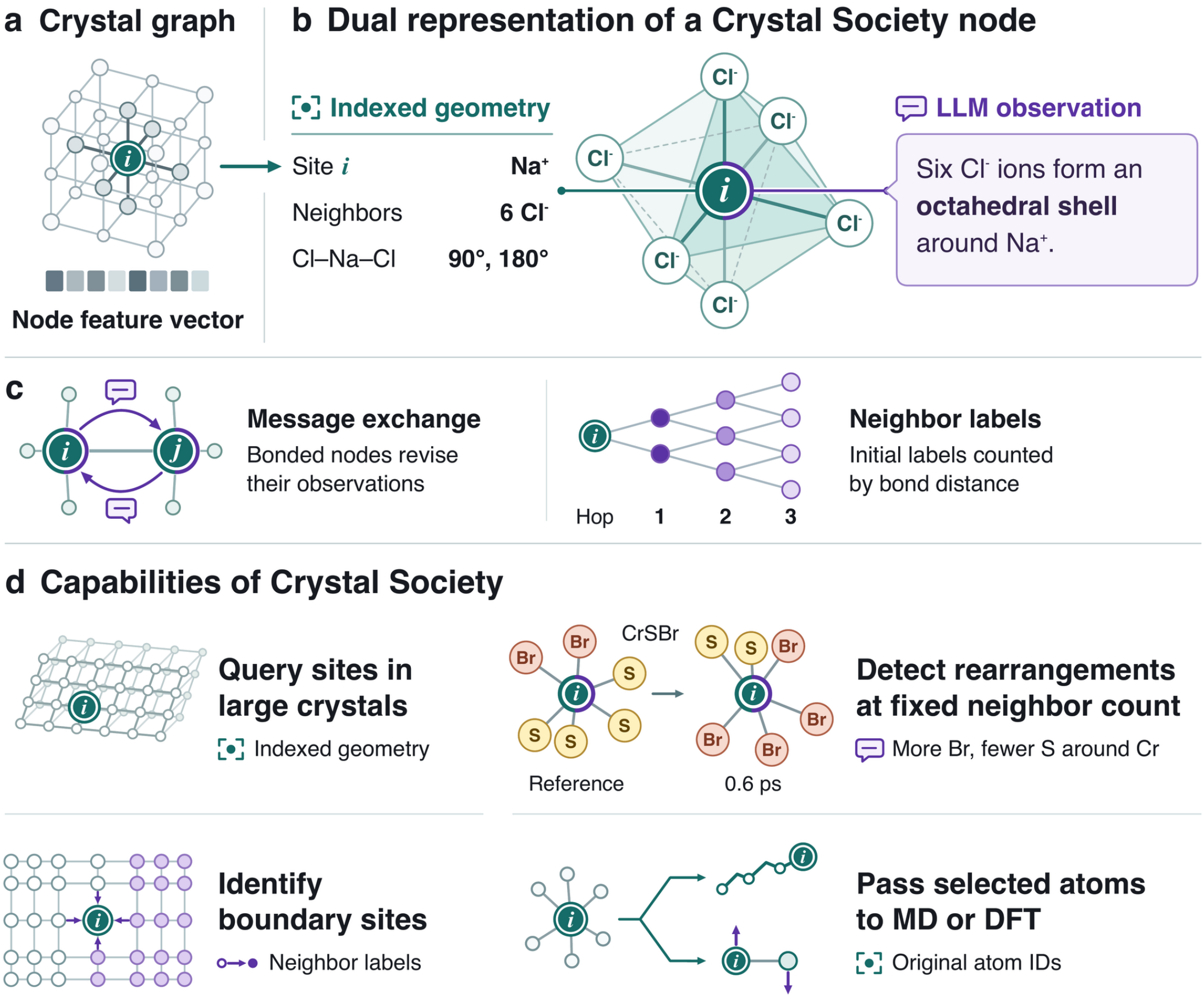

**Figure 1. Geometry and language at each node of a crystal graph.** a, A conventional crystal graph represents atom $i$ with a feature vector. b, Crystal Society preserves the periodic graph and replaces the vector with a record linking geometry to a lightweight language model’s chemical observation, illustrated for $Na^+$ in ideal NaCl. c, Bonded nodes $i$ and $j$ exchange observations. Each node uses the incoming reports to revise its own observation. The graph separately counts initial labels by bond distance. d, Site records support structural queries, detection of rearrangements and boundaries, and atom selection for MD or DFT. In CrSBr, the same Cr atom retains six neighbors as its first shell changes from four S and two Br to two S and four Br.

## Accurate structural reasoning in large crystal cells

Replicating a unit cell preserves each atom’s local coordination while increasing the number of sites a language model must search in a full-cell CIF. Even a simple edit, such as deleting the closest pair of atoms, requires the model to account for periodic boundaries when comparing interatomic distances and identify the correct entries in the coordinate table. We asked whether using Crystal Society as the input representation would help the downstream LLM (GPT-6.1-Sol) maintain its accuracy on structural tasks as crystal size increased.

Each benchmark comprised three structural interpretation tasks and five editing tasks, with seven tasks shared between the two benchmarks. We first evaluated 800 crystals from the Materials Project[19] in their native cells, with 200 crystals in each of four size groups. In the largest group (152–336 atoms), mean accuracy across the eight tasks was 97.9% with Crystal Society, 65.3% with CIF alone and 78.9% with CIF plus a Robocrystallographer description (**Figure 2a**). From structures eligible for all eight tasks, we randomly selected 20 parent crystals with three-dimensional bond networks and 20 with lower-dimensional networks. To vary cell size at fixed composition, we evaluated each parent cell and its 8-, 27- and 64-fold supercells, the largest of which contained 1,024 atoms. At 64-fold replication, Crystal Society retained a mean accuracy of 94.4% across the eight tasks, compared with 56.6–60.0% for the four text representations (**Figure 2b** and **Figure S1**).

An agent interpreting a molecular dynamics trajectory may first need to locate a structural change and then determine how far it extends. We tested this ability on snapshots of 16 materials with defects or locally heated regions, asking the model to locate coordination changes and identify atoms at the boundaries of disordered regions. As target cell size increased from 400 to 3,200 atoms, Crystal Society maintained 100% atom-set F1 across all four sizes (192/192 exact matches), while F1 scores for each augmented CIF input fell to roughly one-quarter of its 400-atom value (**Figure 2c**). On 96 new spatial queries, Crystal Society achieved 100% F1 at the smallest target and 98.2% at the largest (**Figure 2d** and **Table S2**). Crystal Society’s stored site index also had the lowest median token count at every cell size tested (**Figure 2e**).

Together, these results show that Crystal Society enables a language model to locate atoms by their bonding relationships and edit large crystal structures accurately, while reusing the same atom records to answer new spatial questions.

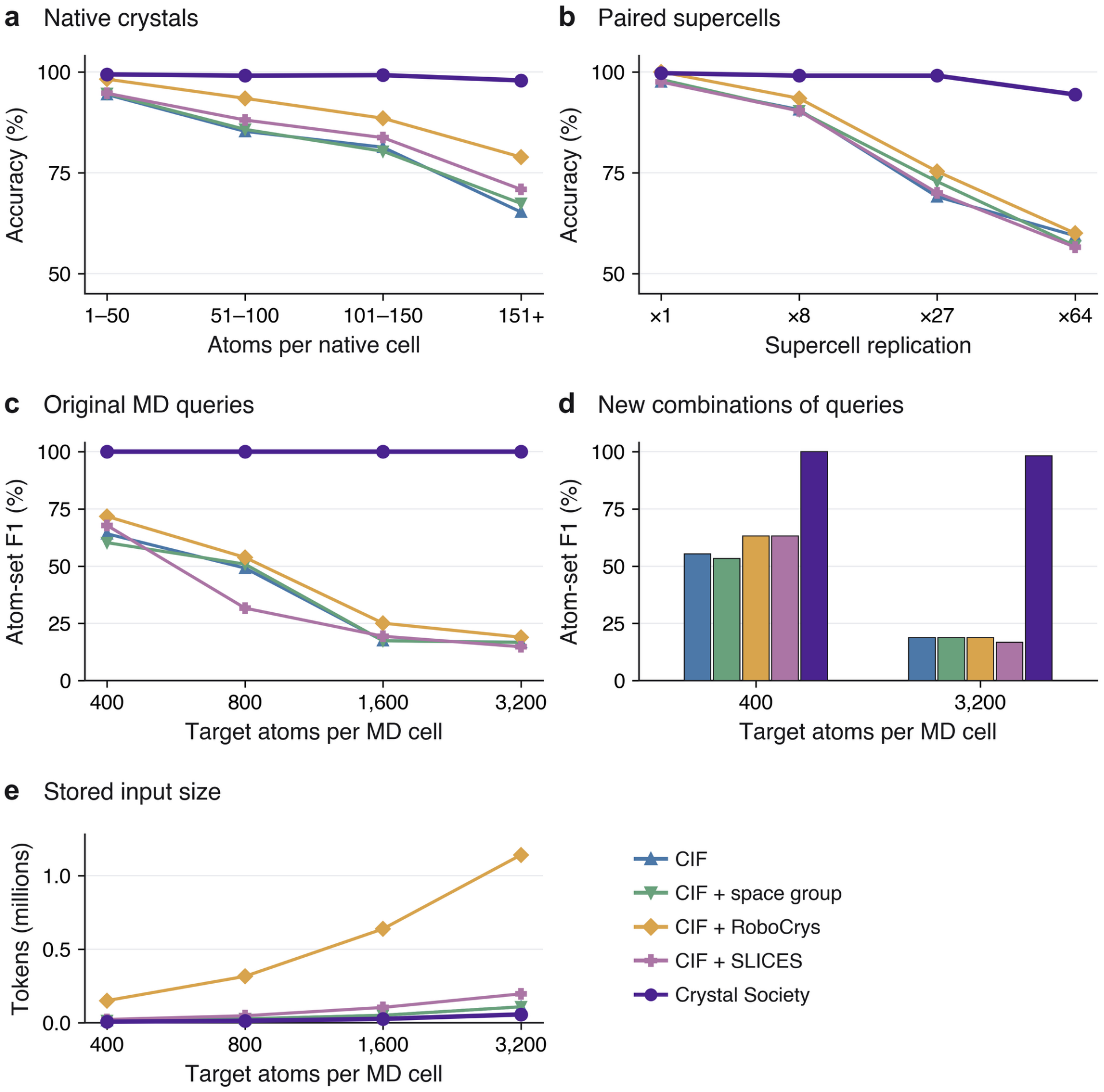

**Figure 2. Accurate structural reasoning in large crystal cells.** a, Mean accuracy across eight structural tasks in 800 native crystals. b, Supercell extensions from 40 parent crystals replicated up to 64-fold. c, Atom-set F1 for 192 original queries across four MD cell sizes. d, 96 new query combinations at the smallest and largest sizes. e, Median stored input length by target cell size.

## What a site-level LLM reveals about local chemistry

A more subtle change can occur when an atom keeps its neighbor count but its chemical surroundings change. To test whether observations written by a site-level LLM help identify local rearrangements, we used the same downstream LLM to assess 12 sites in each of 48 MD snapshots from 16 held-out materials. It classified each site’s local environment relative to a 300 K reference (reference-like, intermediate or rearranged) and assigned each site a spatial label (reference-like interior, rearranged interior or boundary). Local macro F1 ranged from 55.8% to 60.9% across the four text representations. Compared with deterministic Crystal Society, the LLM-annotated implementation achieved higher macro F1 for both local judgments (83.7% versus 79.0%) and spatial judgments (75.5% versus 72.5%) (**Figure 3a**). After we mapped the stored observations to their periodic copies in eightfold supercells, parent–supercell agreement reached 100% for local judgments and 93.2% for spatial judgments (**Figure 3b**).

We next asked whether combining the two components of Crystal Society could help identify local rearrangements that preserve an atom’s coordination number. Adding the LLM site records to the coordination-change and crystallinity flags raised the downstream LLM’s atom-set F1 from 21.9% to 69.7%. The LLM site records alone yielded 38.8% F1, and the combined input performed best in all 16 materials (**Figure 3c**). The coordination flag identified atoms that retained their neighbor count, while the LLM site records helped distinguish which of those atoms had rearranged. Site observations also improved selection when added to continuous geometric measurements (**Table S3**).

We then examined what chemical information the written observations retained about individual atoms. For 48 rearranged atoms with unchanged first-shell coordination, the downstream LLM judged whether the number of neighbors of each element in a wider shell had increased, decreased or stayed the same. We kept the target atom’s geometric measurements, labels and confidence scores fixed and varied the observation text. When the total reference neighbor count was not supplied separately, accuracy reached 65.1% with the target atom’s own observation, compared with 49.5% without observation text and 44.6% with another rearranged atom’s observation from the same material. Supplying the reference count preserved this ordering at 63.4%, 58.3% and 53.0%, respectively (**Figure 3d** and **Table S4**).

Together, these results show how the dual representation in Crystal Society combines precise geometric measurements with site-specific chemical interpretations. Even when an atom retained its coordination number, its own observation helped the downstream LLM identify how the chemical composition of its surroundings had changed.

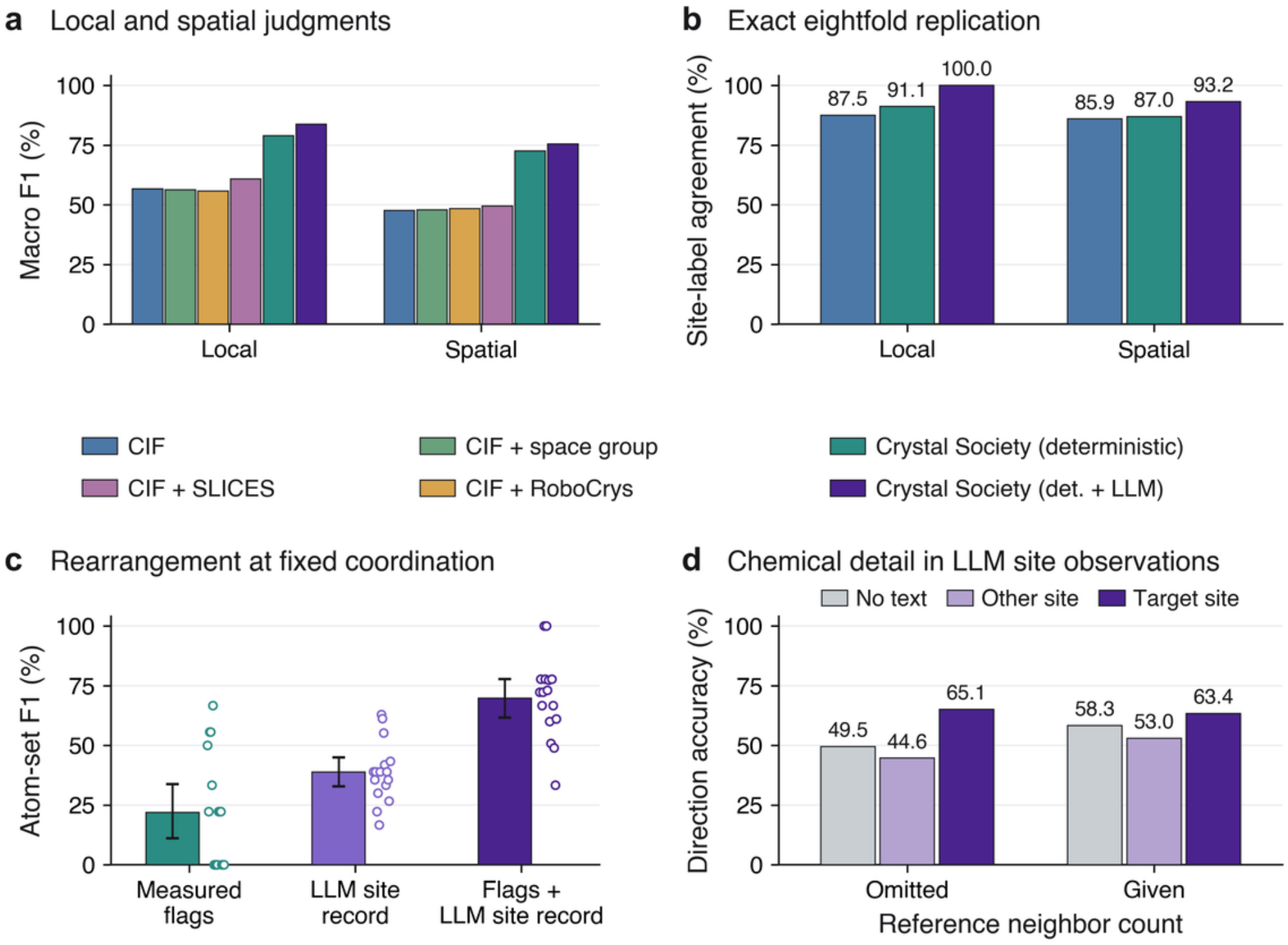

**Figure 3. Reading local environments and combining structural criteria.** a, Local and spatial classification against reference labels across 48 MD snapshots of 16 materials. Each snapshot contributed 12 sites. b, Fraction of sites assigned the same label in a parent cell and its exact eightfold supercell. Each bar represents 192 paired sites from 16 materials. c, Atom-set F1 for selecting rearranged sites with unchanged coordination number. The measured flags describe coordination change and crystallinity. The LLM site record contains a local label, a confidence score and a written observation after three rounds of neighbor exchange. d, Accuracy in identifying increases, decreases and unchanged counts for each element in a wider neighbor shell. The reference total was omitted or given separately for the same 48 sites.

## How the crystal graph gives local observations spatial context

An atom at the edge of a rearranged region can retain a local environment similar to that of an atom deep inside an undisturbed region. We examined how revising an atom’s observation affects local judgments and whether the judgments of its physical neighbors help distinguish boundary sites from interior sites. We repeated the two tasks from **Figure 3a** on snapshots at the 800-atom target, presenting one site at a time. The downstream LLM compared each atom’s shell with the 300 K reference and judged whether the site lay inside a reference-like region, inside a rearranged region or at their boundary. Across 192 sites from 16 materials, Crystal Society achieved the highest macro F1 among the four representations for both local (87.9%) and spatial (72.2%) judgments (**Figure 4a**).

With the coordinates held fixed, Crystal Society let us trace how each atom interpreted the same local geometry before and after receiving reports from its neighbors (**Figure S2**). To test whether the source of a report mattered, we shuffled the sources of these reports. Where possible, we substituted a report from a non-neighbor of the same element and coordination number, matching bonds by element pair and length range. We increased the number of site updates and the number of bonds covered by the neighborhood summary together. Physical neighbors gave higher boundary F1 at all five depths (**Figure 4b**). Local F1 rose above its initial value with either set of neighbors, and the mean scores across depths differed by only 0.2 percentage points (**Figure 4c**).

Shuffling affected both the reports used to revise the central atom’s observation and the initial labels counted at each bond distance. At three updates and three hops, we separated these effects. With the central observation held fixed, restoring physical neighbors to the label counts raised boundary macro F1 from 42.3% to 72.2%, with gains in 15 of 16 materials. With the neighborhood summary held fixed, restoring the actual neighbors whose reports were used for revision changed boundary macro F1 by only 0.01 points (**Figure 4d** and **Figure S3b,c**).

We then varied the number of site updates and the neighborhood radius independently. With the three-hop summary fixed, local macro F1 rose from 81.4% before any update to 87.4% after two updates and 87.9% after three, which we retained as the default (**Figure 4e** and **Figure S3a**). With the central observation fixed after three updates, boundary macro F1 was 67.4% without a neighborhood summary and reached its highest value of 76.4% when the summary included only directly bonded neighbors (**Table S5**).

Updating an atom’s observation helped the downstream LLM classify that site’s local environment. The same observations also carried information beyond the sites that produced them. In the dual representation of Crystal Society, the site-level LLM interprets the local chemistry of each atom, while the periodic graph preserves how these interpretations are distributed across neighboring sites. Together, they help distinguish atoms at the boundary of a rearranged region from those in its interior.

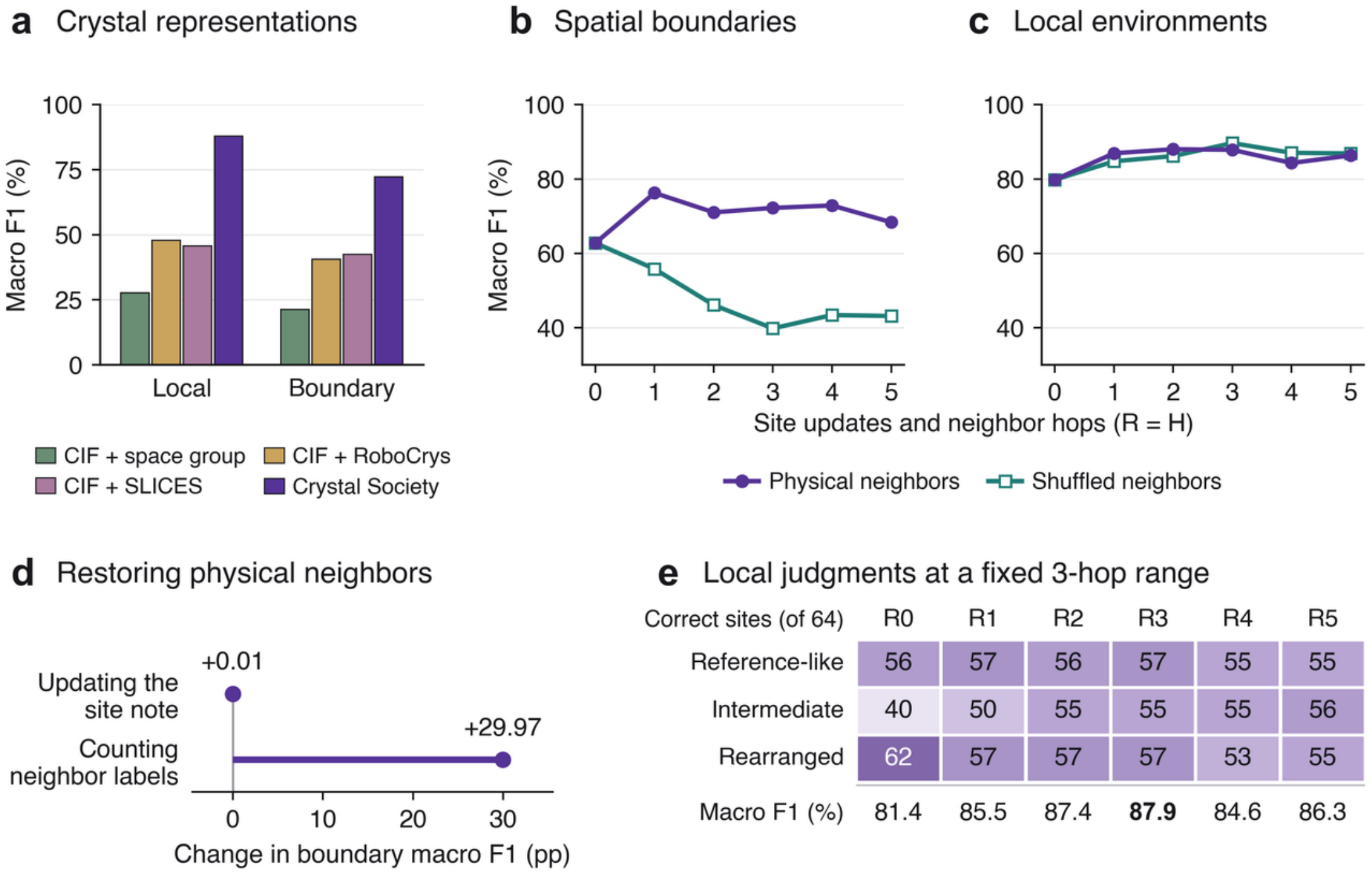

**Figure 4. How site updates and neighbor identity shape structural judgments.** a, The downstream LLM classified the same 192 sites, one at a time, in 16 heated MD snapshots at the 800-atom target. Macro F1 was calculated for each material and averaged across materials. b,c, Spatial and local judgments as the number of site updates (R) and the neighbor-summary radius in bonds (H) increased together. d, Change in spatial macro F1 when physical neighbors replaced shuffled senders in either the site observation or the counts of neighbors’ initial labels. Both comparisons used three updates and three hops. e, Correct local judgments out of 64 sites in each reference class as R varied with the same three-hop summary.

## Crystal Society for site-resolved analysis of molecular dynamics trajectories

To test how Crystal Society could support agent-guided molecular dynamics, we asked the downstream LLM to search an entire crystal for a persistent rearrangement and track the motion of the atoms it selected throughout the trajectory. We compared five input representations on the same 36 MD trajectories from six held-out materials. Each material was simulated at two target cell sizes (800 and 1,600 atoms), with separate trajectories for thermal equilibrium, reversible shear and local heating. The agent received no predefined set of target atoms. In the nine trajectories containing a persistent rearrangement, we scored how accurately the agent identified the atoms within the rearranged region that retained their original number of neighbors. Mean atom-set F1 across materials was 0.0% with CIF, 9.4% with CIF + SLICES and 34.4% with CIF + ASE tools. With Crystal Society, it reached 45.0% using deterministic records and 48.0% using LLM-annotated records (**Figure 5a** and **Table S6**).

For the trajectory measurement, the agent selected the entire rearranged region, the atoms immediately outside and in direct contact with it, and a control group of atoms in the undisturbed bulk. The agent passed the selected atom indices to a common MD analysis tool to measure how far each group moved from its initial positions and what fraction of its original neighbors it retained. The agent met all selection and measurement criteria in six of the nine trajectories containing a rearranged region with LLM-annotated Crystal Society, compared with three using deterministic Crystal Society and two using CIF + ASE tools. Across the 27 trajectories without a rearranged region, the model raised six false alarms with LLM-annotated Crystal Society, three with deterministic Crystal Society and two with CIF + ASE tools (**Figure 5b**).

In the six trajectories that passed with LLM-annotated Crystal Society, the selected region remained displaced after the local heat pulse ended. At 1.5 ps, one picosecond after heating stopped, the mean root-mean-square displacement was 1.63 Å in the rearranged region, 0.55 Å at its boundary and 0.24 Å in the bulk (**Figure 5c**). By linking local chemical environments to simulation indices, Crystal Society enabled the agent to follow the same atoms through cooling and compare their motion with that of the surrounding crystal, as illustrated for CrSBr (**Figure S4**).

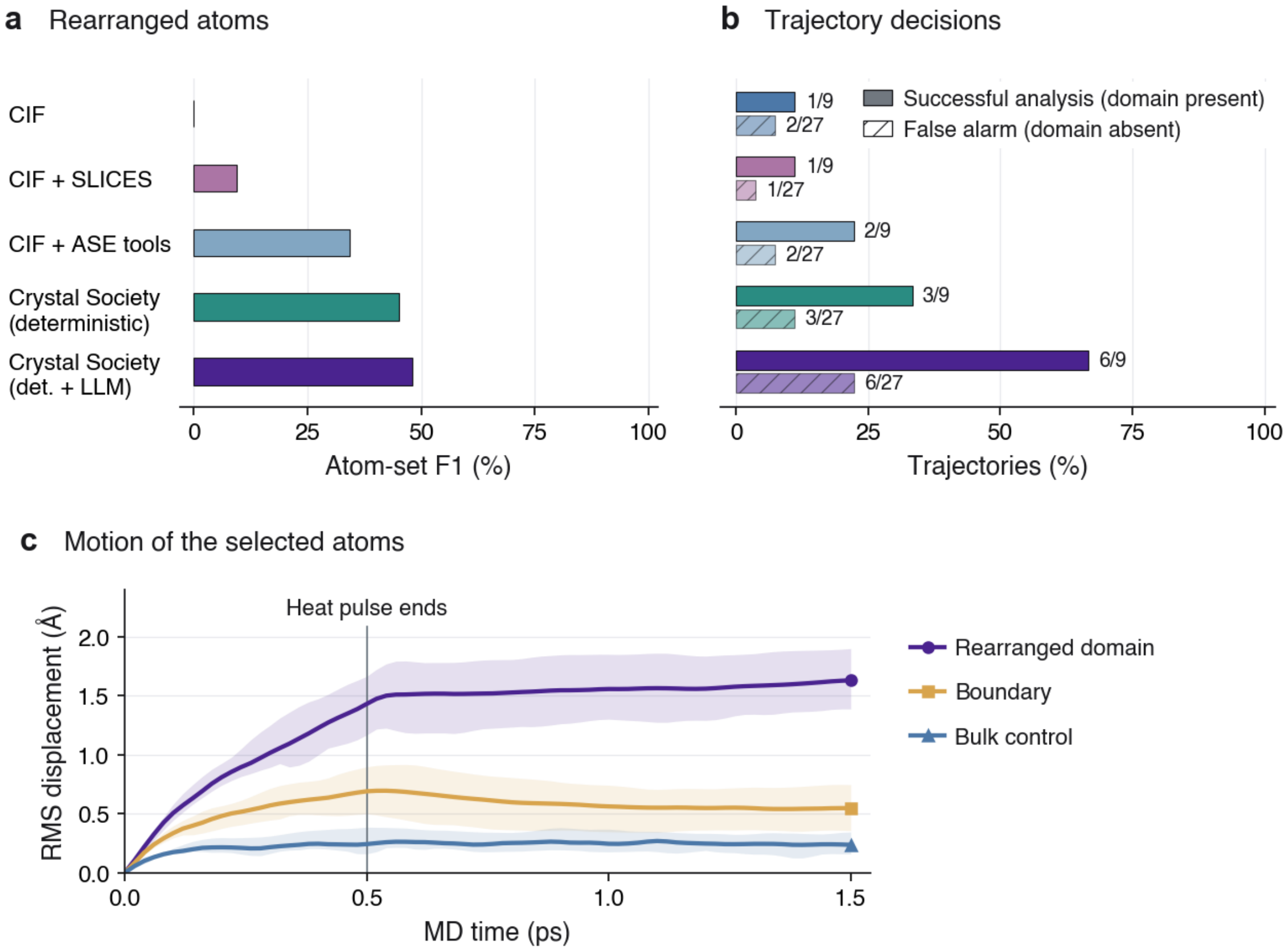

**Figure 5. Tracking rearranged regions in molecular dynamics trajectories.** a, Mean atom-set F1 across six held-out materials for identifying rearranged atoms with unchanged coordination numbers. CIF + ASE tools provides geometric analysis through the Atomic Simulation Environment (ASE)[20] to track changes in periodic neighbors and measure rotation and distortion in selected atom groups. b, Fraction of trajectories with a rearranged region that passed the full analysis (solid bars) and fraction without one in which the agent reported a region (hatched bars). c, Mean root-mean-square displacement of the rearranged region, its boundary and the bulk control across the six successful analyses with LLM-annotated Crystal Society. The local heat pulse ended at 0.5 ps.

## Crystal Society for electronic-state initialization and interatomic potential refinement

We next asked whether Crystal Society could guide first-principles calculations when atomic geometry alone leaves the electronic state ambiguous or when a machine-learned interatomic potential (MLIP) predicts forces poorly in rare local environments.[21] In oxygen-deficient ceria ($Ce_{16}O_{31}$), the two electrons left by an oxygen vacancy can localize on different pairs of Ce atoms.[22] Crystal Society proposed Ce sites 1 and 13, and we used those atom indices to set the initial magnetic moments in a Hubbard-corrected density functional theory (DFT+U) calculation.[23] After relaxation, the electrons localized on Ce sites 1 and 2. This state lay 605 meV below the state reached from uniform initialization and 141 meV above the lowest energy found across ten starting configurations. Crystal Society also proposed five Mn sites for high-spin initialization in $Li_5Mn_{16}O_{32}$ and matched the Ti pair selected by a geometric rule in $Ti_{16}O_{31}$ (**Figure 6a**).

In a separate test of six ceria states, we used the final DFT+U magnetic moments to identify which Ce atoms carried localized electrons. Using their atom indices, we retrieved the mean Ce–O bond length around each of those atoms from Crystal Society’s records for a common reference structure. We summed these lengths for each state and fitted a linear correction to the difference between the DFT+U and MACE energies, leaving one state out at a time. For the uniformly initialized state, which had no localized Ce sites, the correction shifted the predicted relative energy from –718 to +873 meV, close to the DFT+U value of +1,006 meV (**Figure 6b**).

To test whether the downstream LLM could identify sites by their chemical surroundings without relying on row order, we randomly reordered the atoms in each input while preserving their coordinates and neighbors. With either deterministic or LLM-annotated Crystal Society, the model correctly identified the requested sites across all 12 cells, classifying Mn sites by their oxygen environments in the manganese oxides and selecting Ce sites near vacancies in ceria. In the largest cell, which contained 1,530 atoms and six oxygen vacancies, both implementations returned 12 Ce sites that met the specified second-shell criterion. The same model reading the shuffled CIF returned no atom IDs (**Figure 6c** and **Figure S5**).

For force refinement, each method selected four atoms per material from simulation cells containing 2,048–2,591 atoms. We calculated reference forces with $r^2$SCAN DFT[24] for a subcell centered on each selected atom and used the four labeled subcells to fine-tune MACE. The LLM selected atoms from annotated site records in $TiO_2$ and $CsSnBr_3$ and from geometry-ranked candidates with MACE force magnitudes in the other eight materials. Deterministic and LLM-assisted Crystal Society reduced the root-mean-square error (RMSE) of predicted forces on held-out defect configurations in eight and seven of the ten materials, respectively, with mean RMSE ratios of 0.786 and 0.811 relative to base MACE. Two reference methods that selected atoms using MACE’s internal descriptors, Mahalanobis distance and k-nearest-neighbor distance, each improved six materials, with mean ratios of 0.765 and 0.827, respectively. Random selection improved only $CsSnBr_3$ and gave a mean ratio of 1.337 across all ten materials (**Figure 6d**).

In rutile $TiO_2$, both Society implementations selected the same four atoms and reduced the vacancy-force RMSE from 0.186 to 0.174 eV $Å^{-1}$ (**Figure 6e**). In $MgAl_2O_4$, both implementations selected atoms near the oxygen vacancy and the oxygen interstitial, whereas random selection missed both defect environments. Both Crystal Society implementations approximately halved the force error in $MgAl_2O_4$ and $Al_2O_3$. In 3C-SiC, the error remained close to that of base MACE, with ratios of 0.98 for deterministic selection and 1.01 for LLM-assisted selection (**Figure 6f** and **Figure S6**).

Together, these results show how Crystal Society connects the interpretation of local chemical environments to first-principles calculations. In ceria, the atom indices specified the initial magnetic moments and subsequently linked the electron localization sites identified by DFT+U to their geometric records. For force refinement, the selected atoms defined where to calculate reference forces, allowing four labeled subcells per material to improve MLIP predictions across several chemistries.

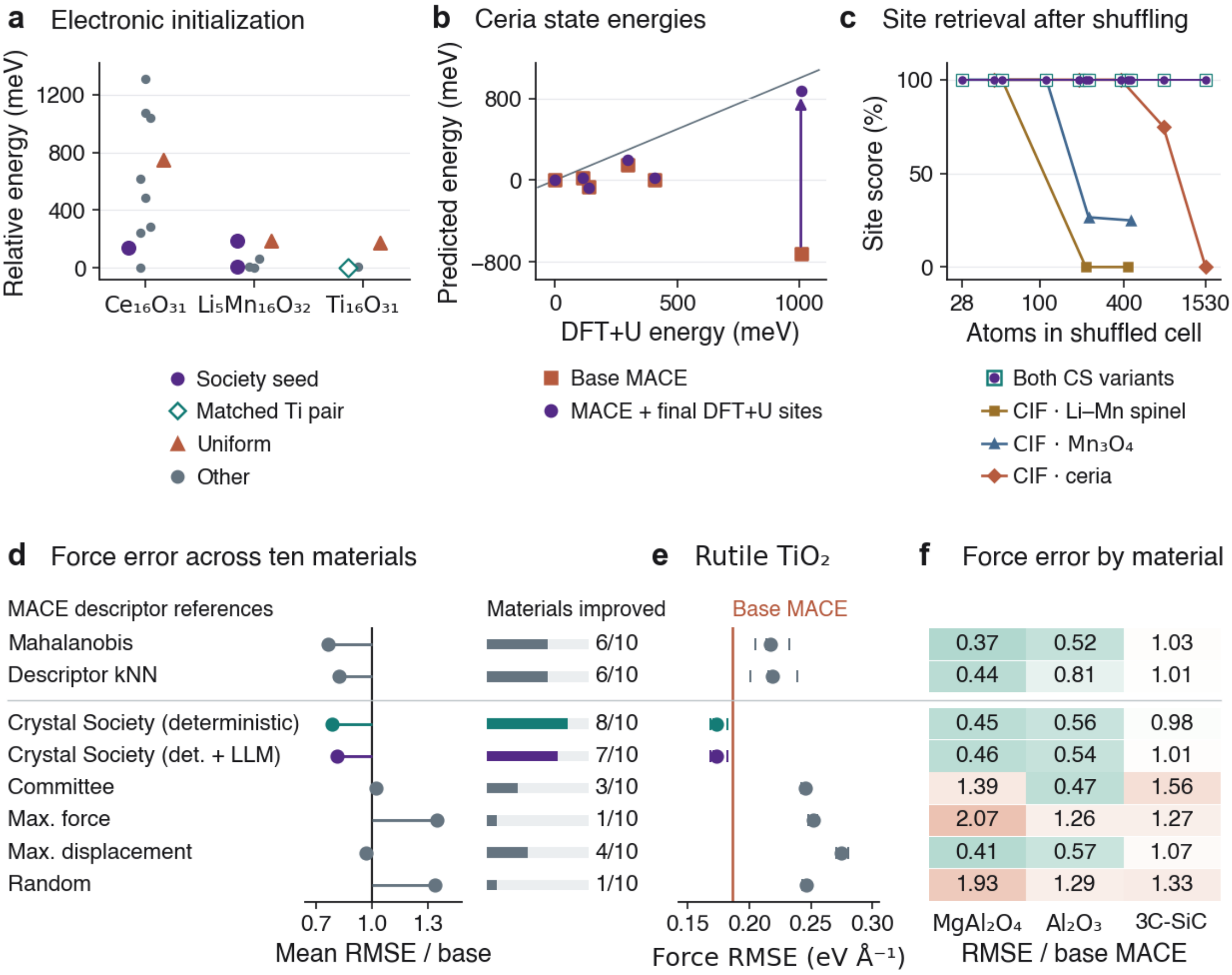

**Figure 6. Electronic-state initialization and interatomic potential refinement with Crystal Society.** a, In the three-oxide energy comparison, Crystal Society proposed Ce sites 1 and 13 to initialize ceria, and the electrons localized on sites 1 and 2 after DFT+U relaxation. b, The MACE energy correction for six ceria states used the final electron localization sites identified by DFT+U (arrow, held-out uniform initialization). c, Both Society implementations recovered the target sites in all 12 cells after the atom order was shuffled (Figure S5). d, Dots show mean held-out force RMSE relative to base MACE, and bars count how many of the ten materials improved after fine-tuning. e, Vacancy-force RMSE in rutile TiO2 is shown for individual training seeds (ticks), their mean (dots) and base MACE (vertical line). f, The heatmap shows force RMSE relative to base MACE in three materials for which the LLM selected from geometry-ranked candidates with MACE force magnitudes.

# Discussion

Crystal Society introduces a dual representation that connects the geometric structure of a crystal with a chemical interpretation of each atomic site. A lightweight LLM at each atom can interpret its local geometry and share a written observation along periodic bonds. Each atom’s simulation index links this observation to the geometric measurements on which it was based. This organization helps explain why the representation works in large cells. Two atoms separated by hundreds of rows in a CIF can still be one bond apart in the graph. Once that relationship is recorded, a downstream LLM can use it to identify an environment, specify a structural edit or trace how far a change extends. New questions about the same crystal can build on those records.

Reordering the atoms in a structure and reassigning their observations have different consequences. The model could still identify chemically eligible sites after we shuffled the atom order in the input. Assigning another atom’s observation to the target site, however, reduced its accuracy in identifying changes in the surrounding chemical composition. An atom can retain its coordination number while the arrangement of its neighbors changes. The deterministic record establishes what was conserved, and the site-level observation helps the model recognize what rearranged. The same principle extends beyond individual sites. Even when an atom’s description was held fixed, the downstream LLM recognized regional boundaries more reliably when the surrounding labels came from its physical neighbors. The value of an observation therefore depends both on which atom produced it and on how that atom is connected to the rest of the crystal. Its written records also let a researcher inspect how an atom revised its interpretation of the same geometry after receiving reports from its neighbors.

In molecular dynamics, identifying which atoms to measure can be as important as the measurement itself. A displacement averaged over the crystal can obscure a rearrangement confined to a small region. With Crystal Society, the agent could define that region by its local chemistry and pass the original atom indices directly to a trajectory tool. It could then test whether the region remained displaced after cooling and how its motion differed from that of the surrounding bulk. The ability to reuse these records also reduced the cost of downstream analysis. Once the site records had been constructed, the mean downstream LLM cost per trajectory was US$0.113 with LLM-annotated Crystal Society and US$0.081 with deterministic records, compared with US$0.327 for CIF with ASE tools (**Table S6**).

Atom indices also allow information to pass in both directions between a crystal representation and a first-principles calculation. A geometry-only MLIP has no explicit input for which atoms host localized electrons, and its force predictions can be unreliable in rare defect environments. In ceria, Crystal Society proposed sites at which to initialize magnetic moments. DFT+U then determined where the electrons localized, and we used the indices of those sites to retrieve the Ce–O bond lengths for the MACE energy correction. For force refinement, the selected atoms instead defined where to calculate new reference forces. This allowed us to direct a limited number of first-principles calculations toward local environments that were poorly represented by the original potential. Fine-tuning on those environments improved predictions for held-out defects across several chemistries.

These applications suggest a broader role for Crystal Society as a common representation for materials-discovery agents. An agent could follow a rearrangement during MD, select sites within it for a more accurate electronic-structure calculation and use the resulting energies or forces to decide which change to make to a candidate crystal. The resulting measurements could, in turn, enrich the records of those same atoms and inform subsequent decisions. By keeping chemical observations linked to the atoms they describe, Crystal Society enables an agent to identify where a structural change occurred and specify which atoms a subsequent calculation should examine.

# Methods

## Construction of Crystal Society

We constructed a periodic graph from each crystal structure, assigning each atom a persistent simulation index. Each node stored the atomic species, coordination number, neighboring atom indices, bond lengths and periodic displacement vectors. For structures with a reference configuration, the records also included changes in local geometry and neighbor composition.

A lightweight LLM (GPT-6-Luna) interpreted the local measurements at each site and generated a chemical observation. For the thermal environment benchmarks, each observation included an environment label and a confidence score. By default, nodes revised their observations over three rounds of exchange with bonded neighbors. The graph retained the initial and revised observations separately and grouped the neighbors’ initial labels by element and shortest bond distance up to three hops.

The downstream LLM (GPT-6.1-Sol) could retrieve individual site records, group atoms by their recorded properties and examine their connectivity. The deterministic implementation retained the geometric records and graph operations without LLM-generated observations (**Table S1**).

## Structural reasoning benchmarks

We obtained crystal structures from the Materials Project and used pymatgen and the Atomic Simulation Environment (ASE) for structure manipulation and evaluation. We evaluated 800 native crystals and constructed supercells from 40 additional parent structures at replication factors of 1, 8, 27 and 64. We randomly permuted the atom order and applied Gaussian coordinate perturbations of 0.05 Å to the replication benchmark.

Each benchmark comprised eight tasks covering structural interpretation and editing. We calculated mean accuracy across tasks, assigning zero to missing or invalid responses. For MD snapshots, we evaluated the predicted atom sets against reference sets computed from the structures. We used the same stored records for the original and subsequent spatial queries (**Table S2**).

## Local environments and spatial boundaries

We evaluated 12 sites per snapshot across 48 locally heated structures from 16 materials. We established structural reference labels using nonaffine displacement and neighbor turnover, calibrated against independent MD simulations at 300 K. Sites were classified as reference-like when both measurements fell at or below their respective 97.5th percentiles and rearranged when both exceeded their 99.5th percentiles. The remaining sites were classified as intermediate.

A site belonged to a reference-like or rearranged interior when at least two-thirds of its distinct neighbors shared its corresponding local classification. Other sites were assigned to the boundary class. We calculated macro F1 for each structure and averaged the scores across materials.

To assess the contribution of site observations, we varied the availability and source of the observation text while retaining the target atom’s numerical measurements. For the neighbor controls, we reassigned reports between chemically and geometrically matched sites where possible. We independently varied the number of observation updates and the radius of the neighborhood summary (**Tables S3–S5**).

## Molecular dynamics and trajectory analysis

We performed MD simulations using the MACE-MPA-0 interatomic potential. For trajectory analysis, we generated 36 trajectories from six materials at two target cell sizes under thermal equilibrium, reversible shear and localized heating. The heating protocol applied a local temperature of 4,000 K for 0.5 ps, followed by cooling at 300 K. We integrated the trajectories using Langevin dynamics with a time step of 0.5 fs and analyzed frames at 20 fs intervals over 1.5 ps.

We defined rearranged regions as connected groups of at least eight atoms exceeding the element-specific thermal thresholds. The same downstream LLM and trajectory analysis tools were used across all five input representations. We evaluated atom selection, region identification and the displacement and neighbor retention of the selected groups (**Table S6**).

## First-principles calculations and potential refinement

We performed spin-polarized DFT+U calculations using VASP with the Dudarev formalism and effective Hubbard parameters of 5.0, 3.9 and 4.2 eV for Ce 4f, Mn 3d and Ti 3d states, respectively. The selected atom indices specified the sites for magnetic initialization. We identified the final electron localization sites from the calculated magnetic moments.

For the six-state ceria energy correction, we summed the mean Ce–O bond lengths around the localized Ce sites in a common reference structure. We fitted a linear correction to the difference between DFT+U and MACE energies using leave-one-out cross-validation.

For force refinement, each selection method identified four atomic environments per material. We extracted the corresponding subcells and calculated reference forces using the $r^2$SCAN functional. We fine-tuned MACE-MPA-0 using three independent training seeds and evaluated force-component RMSE on held-out defect configurations. For each material, we averaged the errors across seeds and normalized them by the error of the original potential (**Figure S6**).